\documentclass[letterpaper, 10 pt, conference]{ieeeconf}

\IEEEoverridecommandlockouts                              

\pdfoutput=1

\usepackage{cite}
\usepackage{amsmath,amssymb,amsfonts}
\usepackage{algorithm}
\usepackage{algpseudocode}
\usepackage{graphicx}
\usepackage{textcomp}
\usepackage{xcolor}
\usepackage{bm}

\newtheorem{definition}{Definition}
\def\BibTeX{{\rm B\kern-.05em{\sc i\kern-.025em b}\kern-.08em
    T\kern-.1667em\lower.7ex\hbox{E}\kern-.125emX}}
\newcommand{\mrm}[1]{\mathrm{#1}}
\newcommand{\at}{{\,\vert\,}}

\author{Mario Hermle and Peter Eberhard
\thanks{The authors are with the Institute of Engineering and Computational Mechanics, University of Stuttgart, Stuttgart, Germany. %
        {\tt\small \{mario.hermle, peter.eberhard\}@itm.uni-stuttgart.de}}
}

\begin{document}

\title{\LARGE \bf Data-Efficient Estimation of Safe Operating Regions \\ for Dependable Maglev Control\\
}


\maketitle
\thispagestyle{empty}
\pagestyle{empty}

\begin{abstract}
Safe operation of high-speed Maglev systems requires a redundant control architecture which can detect potentially dangerous situations and activate a backup system if necessary.
This work presents a data-efficient method for estimating such dependable operating regions for online safety monitoring.
The approach leverages Gaussian Process Classification to construct a probabilistic approximation of all dependable states through closed-loop simulations.
An active learning strategy is employed to minimize the number of required simulations.
The resulting probabilistic dependable set enables early detection of safety-critical situations, even before nominal safety constraints are violated.
Simulation results demonstrate the effectiveness of the approach in an exemplary crash scenario.
\end{abstract}


\section{Introduction}
The control system of high-speed magnetic levitation (Maglev) vehicles based on the electromagnetic suspension (EMS) principle is essential for stable and safe operation.
The controller design must satisfy three fundamental requirements: closed-loop stability, safety, and dependability under varying operating conditions.
Stability ensures that the system converges to the desired equilibrium point, while safety is typically defined in terms of constraints, such as actuator limits.
Furthermore, a dependable control design enables the detection of potentially dangerous situations and the activation of a backup system if necessary, introducing redundancy to the control architecture.
However, achieving these properties for nonlinear, unstable systems on embedded hardware with limited computational resources remains a challenging task.
Model Predictive Control (MPC) offers an established framework for such systems, making it a promising approach for safety-critical applications~\cite{FerreauEtAl16,ZavitsanouEtAl16}.
Stability and recursive feasibility of MPC controllers are usually achieved by design using terminal constraints and costs, which enable stability proofs using Lyapunov's direct method~\cite{GruenePannek17}. 
Robust MPC builds in margins towards uncertainty in the optimization problem, which generally comes at a price of conservativeness and higher computational complexity~\cite{Johansen17}.
In general, even with formal stability guarantees, a safety-critical controller has to be evaluated in simulation or experiment and redundancy measures have to be implemented.

In~\cite{Johansen17}, a more practical approach to achieve a dependable control architecture for embedded MPC is proposed.
The core idea is to continuously monitor the system state online and to determine whether it is safe to use the MPC controller in regular operation conditions or if a backup system has to be activated.
In~\cite{SchmidEbelEberhard22}, this dependable MPC framework is applied to a Maglev system by encoding all dependable states in a binary-tree classifier for fast online evaluation.
However, the brute-force computation of the dependable set is very time-consuming, requiring millions of simulations of the closed-loop system and suffering from the curse of dimensionality. 
Data-driven approaches offer a promising alternative to efficiently approximate the dependable set with a limited number of simulations.
In this context, Gaussian Processes (GPs) have been successfully applied for estimating attractive regions of nonlinear systems~\cite{BerkenkampEtAl16,WangEtAl23}.

This work introduces a data-efficient approach for estimating safe operating regions for dependable Maglev control.
The main contribution is to use Gaussian Process Classification~(GPC) to compute an inner approximation for the set of dependable states.
By leveraging the classifier's uncertainty estimate, an active learning strategy is employed to minimize the number of required simulations. 
Additionally, it provides probabilistic safety estimates for the safe operating region.
In the following, the Maglev system dynamics and the standard MPC control design are introduced first. 
Then, the concept of dependable control together with the data-driven estimation of the dependable set is presented.
Finally, the proposed approach is applied to the Maglev system and validated in a closed-loop simulation of a safety-critical ride scenario.

\section{Maglev System Dynamics}
\begin{figure}
    \centering
    \includegraphics{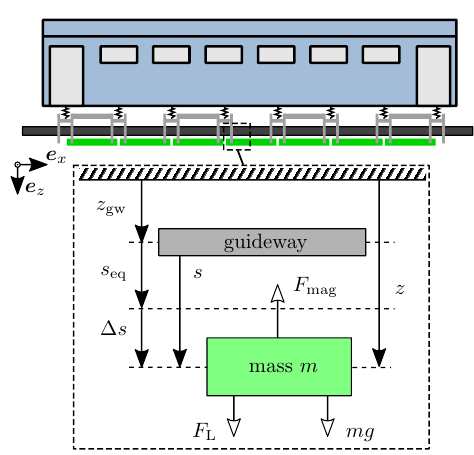}
    \caption{Magnetic wheel model of a levitation half-magnet as an unsprung mass with forces acting on it.}
    \label{fig:maglev_system}
\end{figure}

The considered Maglev system is based on the high-speed Maglev vehicle Transrapid.
A detailed description of the Trans\-rapid vehicle is given in~\cite{DellnitzEtAl12}.
EMS-type Maglev systems, such as the Transrapid, require active feedback control to maintain stable levitation, as the open-loop dynamics is unstable.
For control design, a simplified model of the levitation dynamics is usually employed, following the so-called magnetic wheel approach introduced in~\cite{GottzeinMeisingerMiller80}. 
This simplified model, the so-called magnetic wheel, captures the mechanical and electromagnetic dynamics of one levitation half-magnet.
Each levitation magnet is attached to the levitation chassis, which is connected to the vehicle body via a soft suspension.
One levitation magnet is made of two half-magnets, which are independently controlled by a corresponding magnet control unit.
Fig.~\ref{fig:maglev_system} illustrates the magnetic wheel model for the levitation system, where the unsprung mass~$m$ accounts for the mass of one half-magnet.
The forces acting on the unsprung mass are the force of gravity~$mg$, the electromagnetic force~$F_\mrm{mag}$ generated by the electromagnet, and a constant load force~$F_\mrm{L}$ caused by additional loads such as the passenger cabin.

\subsection{State-Space Model for Control Design}
The air gap~$s(t)$ is defined as the distance between the absolute position of the electromagnet~$z(t)$ and the guideway position~$z_\mrm{gw}(t)$, i.e., $s(t) = z(t) - z_\mrm{gw}(t)$.
The equation of motion for the vertical dynamics of the unsprung mass is given by Newton's second law
\begin{equation}
    \label{eq:maglev_newton}
    m \ddot{z} = mg - F_\mrm{mag}(s, I) + F_\mrm{L}\;.
\end{equation}
The electromagnetic force~$F_\mrm{mag}$ depends on the air gap~$s$ and the electric current~$I(t)$ flowing through the electromagnet, modeled by the nonlinear ODE
\begin{equation}
    \label{eq:maglev_dynamics}
    \dot{I}= \alpha\big(s, \dot{s}, I\big)I + \beta\big(s, I\big)U\,.
\end{equation}
The nonlinear functions $\alpha(s, \dot{s}, I)$, $\beta(s,I)$, and $F_\mrm{mag}(s,I)$ are given as look-up tables based on a detailed magnet model, which captures effects such as eddy currents and magnetic saturation among others~\cite{SchmidEtAl21}.
The system state is defined relative to the equilibrium point~$\bm{x}_\mrm{eq}=\begin{bmatrix}s_\mrm{eq} & 0 & I_\mrm{eq}\end{bmatrix}^\top$ with $\Delta s = s - s_\mrm{eq}$ and $\Delta I = I - I_\mrm{eq}$, yielding the state vector $\bm{x} = \begin{bmatrix}\Delta s & \dot{s} & \Delta I\end{bmatrix}^\top$ and input~$u = \Delta U = U-U_\mrm{eq}$.
The continuous-time open-loop system dynamics in state-space form is given by
\begin{equation}
	\label{eq:state_space_ODE}
	\dot{\bm{x}}(t) =
	\bm{f}(\bm{x},u) =
	\begin{bmatrix}
		x_2 \\[0.5em]
		g + \frac{F_{\mrm{L}} - F_{\mrm{mag}}(x_1, x_3)}{m}\\[0.5em]
		\alpha(x_1  , x_2, x_3) x_3 + \beta(x_1, x_3) u
	\end{bmatrix}\,.
	\;
\end{equation}
Note, that the guideway is considered to be stationary yielding~$\dot{z}(t)_\mrm{gw}=0$ over the prediction horizon. 
The input voltage applied to the electromagnet is limited, which is considered by the input constraint~$u \in [u_{\min},\, u_{\max}]$ in the control design.
The system's output is given by $\bm{y} = \begin{bmatrix}s & \ddot{z} & I\end{bmatrix}^\top$, which corresponds to the measured signals on the real vehicle.

\subsection{Nonlinear Model Predictive Control}\label{sec:NMPC}
Nonlinear model predictive control (NMPC) has shown promising results for high-speed Maglev control in various studies~\cite{KarglEtAl25,HermleKarglEberhard25,HermleKarglEberhard25a}.
The reason for this is that NMPC can systematically handle nonlinear dynamics as well as state and input constraints, which is highly relevant for the given Maglev system.
The general idea of model predictive control is to repeatedly solve an optimal control problem~(OCP) over a finite prediction horizon based on the current state measurement~\cite{RawlingsMayneDiehl17}.
The OCP is solved at each sampling time step~$t_k=k\delta$ with $k\in\mathbb{N}_0$ and sampling period~$\delta$ over a finite prediction horizon of length~$T$.
Subsequently, only the first part of the computed input trajectory~$u_\mrm{MPC}(t_k) = u^*(t_k,\vert\, t_k)$ is applied to the plant.
Note that the applied input is held constant over the sampling period~$\delta$, i.e., a zero-order hold is used.
The formulation of the OCP of one half magnet using the model equations~\eqref{eq:state_space_ODE} is given by
\begin{subequations}
\label{eq:ocp_levitation}
\begin{align}
	\label{eq:ocp_levitation_a}
	& \hspace{-3.6cm}\underset{u(\cdot \at t_k)}{\mrm{minimize}} \int_{t_k}^{t_k + T} \bm{y}^\top(t \at t_k) \bm{Q} \bm{y}(t \at t_k) + R u^2(t \at t_k) \;\mrm{d}t \\
	\label{eq:ocp_levitation_b}
	\mrm{subject~to} \quad \bm{x}(t_k \at t_k) &= \hat{\bm{x}}(t_k)\;, \\
	\label{eq:ocp_levitation_c}
	\dot{\bm{x}}(t \at t_k) &= \bm{f}\big(\bm{x}(t \at t_k), u(t \at t_k)\big) \;, \\
	\label{eq:ocp_levitation_d} 
	u(t \at t_k) &\in \mathcal{U}
\end{align}
\end{subequations}
with $t \in [t_k, \; t_k + T)$. Equation~\eqref{eq:ocp_levitation_a} defines the cost function to be minimized, where $\bm{Q} = \operatorname{diag} (Q_s,\, Q_{\ddot{z}},\, Q_I) \succeq 0$ and $R > 0$ are weighting matrices for the output and input, respectively.
The initial condition for prediction is set in Equation~\eqref{eq:ocp_levitation_b} with the current state measurement~$\hat{\bm{x}}(t_k)$ at time~$t_k$.
To predict the future system behavior, the model dynamics~\eqref{eq:state_space_ODE} are enforced as a dynamical constraint in Equation~\eqref{eq:ocp_levitation_c}.
The input constraint is given in Equation~\eqref{eq:ocp_levitation_d} with the admissible input set~$\mathcal{U}=[u_\mathrm{min},\, u_\mathrm{max}]$.

\section{Dependable NMPC}
In practice, safety is often defined in terms of state and input constraints.
While safe operating regions may be defined by simple inequality constraints, e.g. based on the maximum torque of a motor, or the maximum allowable speed of a vehicle,
they only provide a priori information about safety.
In case of MPC, the control may only react once a constraint violation is predicted within the finite prediction horizon.
A general notion of safety can thus only be established by evaluating the closed-loop system, especially when dealing with unstable nonlinear systems.

\begin{figure}
    \centering
    \includegraphics{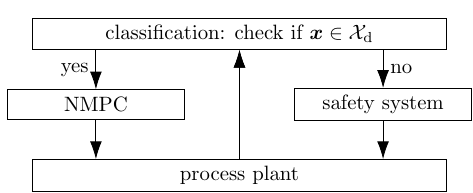}
    \caption{Dependable MPC architecture for Maglev control.}
    \label{fig:dependable_mpc}
\end{figure}

Rather than restricting the OCP any further, a dependable control architecture for embedded MPC as proposed in~\cite{Johansen17} and \cite{SchmidEbelEberhard22} is deployed for the Maglev system.
Instead of trying to guarantee closed-loop stability by design, an online performance monitor continuously evaluates if the system's current state is inside a dependable set~$\mathcal{X}_\mrm{d}$, determining whether to use the MPC controller or switch to a backup safety system, see Fig.~\ref{fig:dependable_mpc}.
This dependable control approach is conceptually related to safety-filters~\cite{WabersichEtAl23}.
The exact computation of the dependable set of the nonlinear system~\eqref{eq:state_space_ODE} is hard or even impossible, which is further complicated by the fact that the control policy is only implicitly defined by the OCP~\eqref{eq:ocp_levitation}.
Thus, the dependable set is approximated by a data-driven classifier based on closed-loop simulation.
Subsequently, the efficient computation of the dependable set~$\mathcal{X}_\mrm{d}$ for the given Maglev system is presented, which is in the end the key component of the online performance monitor.

\subsection{Problem Statement}
Consider the nonlinear, continuous-time dynamical system~\eqref{eq:state_space_ODE}
with the control policy $\pi(\bm{x}) = u_\mrm{MPC}(\bm{x})$ computed by the NMPC controller based on~\eqref{eq:ocp_levitation}.
The closed-loop system is treated as a black-box system, i.e., its governing equations are unknown since the control policy is only implicitly defined by the OCP. 
The goal is to find a dependable set~$\mathcal{X}_\mrm{d}$ in state-space for which the controller renders the closed-loop system safe and stable.
While the dependable set could be defined using alternative concepts such as (robust) control invariant sets or reachable sets, in this work the focus lies on the region of attraction (ROA) as the dependable set~$\mathcal{X}_\mrm{d}$.
\begin{definition}[Safe-ROA]\label{def:safeROA}
A state $\bm{x}_0 \in \mathbb{R}^{n_x}$ is said to belong to the \emph{safe region of attraction}~$\mathcal{R}$ (safe-ROA) of the equilibrium $\bm{x}_\mrm{eq}$ under the control policy $\pi(\bm{x})$ if the corresponding closed-loop trajectory $\bm{x}(t; \bm{x}_0)$ satisfies the following conditions~\cite{Khalil02}:
\begin{enumerate}
    \item The state converges to the equilibrium, i.e., 
    \begin{equation}
        \lim_{t \to \infty} \bm{x}(t; \bm{x}_0) = \bm{x}_\mrm{eq}.
    \end{equation}
    \item The state and input trajectories remain admissible for all time, i.e., 
    \begin{equation}
        \bm{x}(t; \bm{x}_0) \in \mathcal{X}, \quad \bm{\pi}(\bm{x}(t; \bm{x}_0)) \in \mathcal{U} \quad \forall t \ge 0
    \end{equation}
    with state and input admissible sets~$\mathcal{X} \subseteq \mathbb{R}^{n_x}$ and $\mathcal{U} \subseteq \mathbb{R}^{n_u}$, respectively.
\end{enumerate}
\end{definition}

Any state $\bm{x}_0$ belongs either to~$\mathcal{R}$, or to its complement set $\overline{\mathcal{R}}$, which corresponds to the set of all unsafe states.
Hence, a binary label 
\begin{equation}
    \label{eq:label_definition}
    y(\bm{x}_0) =
    \begin{cases}
        1 & \text{if } \bm{x}_0 \in \mathcal{R},\\[4pt]
        0 & \text{if } \bm{x}_0 \in \overline{\mathcal{R}}
    \end{cases}
\end{equation}
can be assigned to each state~$\bm{x}_0$.
By simulating the closed-loop system~$\dot{\bm{x}}=\bm{f}(\bm{x}, \bm{\pi}(\bm{x}))$ with $\bm{x}(0)=\bm{x}_0$, a dataset of initial states and their corresponding labels can be obtained.
However, only a finite number of samples can be generated.
Hence, the objective is to construct a data-driven approximation of $\mathcal{R}$ with as few samples as possible.

\section{Probabilistic Approximation with Gaussian Process Classification}
Since the exact computation of the safe-ROA~$\mathcal{R}$ is intractable for the given system~\eqref{eq:state_space_ODE}, it is approximated by a classifier based on Gaussian Process Classification.
Compared to other classification methods, such as decision trees or neural networks, GPC generalizes well from limited data and provides a principled way to quantify uncertainty in the classification, enabling an efficient active learning strategy to minimize the number of required simulations.
\begin{definition}[Probabilistic safe-ROA]\label{def:probsafeROA}
    A set $\mathcal{R}_\delta \subseteq \mathbb{R}^{n_x}$ is called a \emph{probabilistic safe region of attraction} with confidence level~$1-\delta \in [0,1]$ if
    \begin{equation}
        p\left(\bm{x}_0 \in \mathcal{R}\;|\; \bm{x}_0 \in \mathcal{R}_\delta \right) \ge 1 - \delta \,.
    \end{equation}
\end{definition}
\noindent
In other words, $\mathcal{R}_\delta$ is an inner approximation of the true safe-ROA~$\mathcal{R}$.
Every state $\bm{x}_0 \in \mathcal{R}_\delta$ is classified as safe with probability at least~$1-\delta$, where the probability reflects uncertainty due to the finite simulation data used to approximate $\mathcal{R}$.

\subsection{Gaussian Process Classification}
Gaussian Processes (GPs) provide a non-parametric Bayesian framework for modeling unknown functions from data~\cite{RasmussenWilliams06}.
GPC extends GPs to discrete outputs by introducing a non-Gaussian likelihood relating latent continuous values to binary labels, enabling probabilistic decision boundary modeling with confidence estimates.
The uncertainty quantified by the GP classifier is \emph{epistemic uncertainty}, arising from limited training data in the continuous state space.
For any unobserved state $\bm{x}$, the GP is uncertain whether it belongs to $\mathcal{R}$ or $\overline{\mathcal{R}}$ because the true membership is determined by computationally expensive closed-loop simulations that cannot be performed for all states.
The GP standard deviation $\sigma(\bm{x})$ thus reflects the lack of nearby labeled samples, being large in sparsely sampled regions and small near training points.

Consider the labeled dataset~$\mathcal{D} = \left\{\bm{X}, \bm{y}\right\}$ consisting of~$N_\mrm{s}$ samples with~$\bm{X} = \begin{bmatrix}\bm{x}_1 & \ldots & \bm{x}_{N_\mathrm{s}}\end{bmatrix}^\top$ representing the states and corresponding labels $\bm{y} = \begin{bmatrix}y_1 & \ldots & y_{N_\mathrm{s}}\end{bmatrix}^\top$ following~\eqref{eq:label_definition}.
GPC introduces a latent function~$g(\bm{x})$ that maps inputs to latent function values, which are subsequently transformed into class probabilities.
A GP prior is placed over this latent function
\begin{equation}
    g(\bm{x}) \sim \mathcal{GP}\left( m(\bm{x}), k(\bm{x}, \bm{x}')\right),
\end{equation}
where $m(\bm{x})$ denotes the mean function and $k(\bm{x}, \bm{x}')$ is a covariance function encoding smoothness and correlation across the state space.
Here, a zero mean function $m(\bm{x})=0$ is assumed and a squared exponential covariance function is employed
\begin{equation}\label{eq:kernel}
    k_\mrm{SE}(\bm{x}, \bm{x}') = \sigma^2 
    \exp\!\left(
        -\tfrac{1}{2} 
        (\bm{x} - \bm{x}')^\top \Lambda^{-1} (\bm{x} - \bm{x}')
    \right),
\end{equation}
where $\sigma^2$ is the variance and $\Lambda = \mathrm{diag}\left(\ell_1^2,\, \ldots,\, \ell_{n_x}^2\right)$ are length-scale hyperparameters for each input dimension, which are summarized in the parameter vector~$\bm{\theta} = \begin{bmatrix} \sigma^2 & \ell_1^2 & \ldots & \ell_{n_x}^2 \end{bmatrix}^\top$.
Since the resulting posterior is non-Gaussian, it is approximated using the Expectation Propagation (EP) method, yielding a Gaussian latent predictive distribution
\begin{equation}
    \label{eq:latent_predictive_distribution}
    p(g_* \mid \bm{x}_*, \bm{X}, \bm{y}) \approx \mathcal{N}\big(\mu_*, \sigma^2_*\big)\;
\end{equation}
for a new input~$\bm{x}_*$, where $\mu_*=\mu(\bm{x}_*)$ and $\sigma^2_*=\sigma^2(\bm{x}_*)$ denote the mean and variance at~$\bm{x}_*$, respectively.
The predicted class probability is then obtained with
\begin{equation}
    \label{eq:gpc_predictive_distribution}
    p(y_* = 1 \mid \bm{x}_*, \bm{X}, \bm{y}) \approx 
    \Phi\!\left(
        \frac{\mu_*}{\sqrt{1 + \sigma^2_*}}
    \right)\;,
\end{equation}
where $\Phi(\cdot)$ is the cumulative distribution function (CDF) of the standard normal distribution.
A more detailed introduction on GPC can be found in \cite{RasmussenWilliams06}.

The predictive Gaussian model characterized by $\mu(\cdot)$ and $\sigma^2(\cdot)$ enables the definition of confidence intervals around the decision boundary.
A probabilistic safety certificate is defined via the \emph{lower confidence bound} (LCB)
\begin{equation}
    \label{eq:lower_confidence_bound}
    \mrm{LCB}(\bm{x}) = \mu(\bm{x}) - \beta \sigma(\bm{x}) \; ,
\end{equation}
where $\beta > 0$ determines the confidence level. The LCB conservatively estimates the latent function by subtracting $\beta$ times the predictive uncertainty from the mean, accounting for epistemic uncertainty in regions with limited data.
Setting $\beta = -\Phi^{-1}(\delta)$ ensures that, under the Gaussian EP approximation of the posterior, the latent function value at $\bm{x}$ lies above the LCB with probability at least $1 - \delta$.
Thus, the probabilistic safe-ROA~$\mathcal{R}_\delta$ is computed as the set of all states where the LCB is positive, i.\,e.,
\begin{equation}
    \mathcal{R}_\delta = \big\{\bm{x} \in \mathbb{R}^{n_x}\,|\, \mrm{LCB}_{\beta}(\bm{x}) > 0 \big\}
\end{equation}
such that the predicted label $y_\mrm{pred} = 1$ for all $\bm{x}\in \mathcal{R}_\delta$.

\subsection{Active Learning}
To minimize the number of required simulations, an active learning strategy that selects the most informative states is proposed.
The key idea is to focus sampling on regions where the GP~model exhibits high predictive uncertainty, which frequently occurs near the decision boundary separating safe and unsafe states.
To select the next sampling point, 
\begin{equation}\label{eq:active_learning_optimization}
    \underset{\bm{x} \in \mathbb{R}^{n_x}}{\mrm{minimize}} \; \frac{\mu(\bm{x})^2}{1 + \sigma^2(\bm{x})}
\end{equation}
is solved at each active learning iteration.
This minimization problem prioritizes states that are both close to the decision boundary, i.\,e., $\mu(\bm{x})\approx 0$, and associated with high uncertainty, i.\,e., where $\sigma^2(\bm{x})$ is large, enabling efficient exploration and expansion of the probabilistic safe-ROA.

\subsection{Data Labeling}
In practice, the simulation is run for a finite time horizon~$T_\mrm{sim} \gg T$ which is chosen sufficiently large to allow for convergence to the equilibrium.
Subsequently, convergence is assessed based on whether the state reaches a small neighborhood around the equilibrium 
\begin{equation}\label{eq:state_label}
    \|\bm{x}(T; \bm{x}_0)\|_2 \le \epsilon
\end{equation}
for some small threshold~$\epsilon>0$.
If this condition is met and the constraints are violated by the state and input trajectories during the simulation, the initial state is labeled according to~\eqref{eq:label_definition}.

\subsection{Algorithm}
The overall algorithm for probabilistic safe-ROA estimation with active learning is compactly summarized in Algorithm~\ref{alg:certified-expansion}.
Starting from an initial dataset~$\mathcal{D}_0$ of labeled states, the algorithm iteratively trains a GP classifier and selects new sampling points by solving~\eqref{eq:active_learning_optimization}.
The closed-loop system is then simulated starting from the selected state to obtain its label, which is added to the dataset for the next iteration.
\begin{algorithm}
\caption{Probabilistic safe-ROA with Active Learning}
\label{alg:certified-expansion}
\begin{algorithmic}
\Require initial dataset $\mathcal{D}_0,\,$ 
\State $\mathcal{D} \gets \mathcal{D}_0$
\While{stopping criterion not met}
    \State compute GP classifier based on $\mathcal{D}$
    \State $\bm{x}^+ \gets $ solve~\eqref{eq:active_learning_optimization} \Comment{next sampling point}
    \State run closed-loop simulation from initial state $\bm{x}^+$ 
    \State obtain label $y(\bm{x}^+)$~\eqref{eq:state_label}
    \State $\mathcal{D} \gets \mathcal{D} \cup \{(\bm{x}^+, y(\bm{x}^+))\}$
\EndWhile
\State \Return GP defining $\mathcal{R}_\delta$
\end{algorithmic}
\end{algorithm}

\section{Results}
\begin{figure*}[t]
    \centering
    \includegraphics{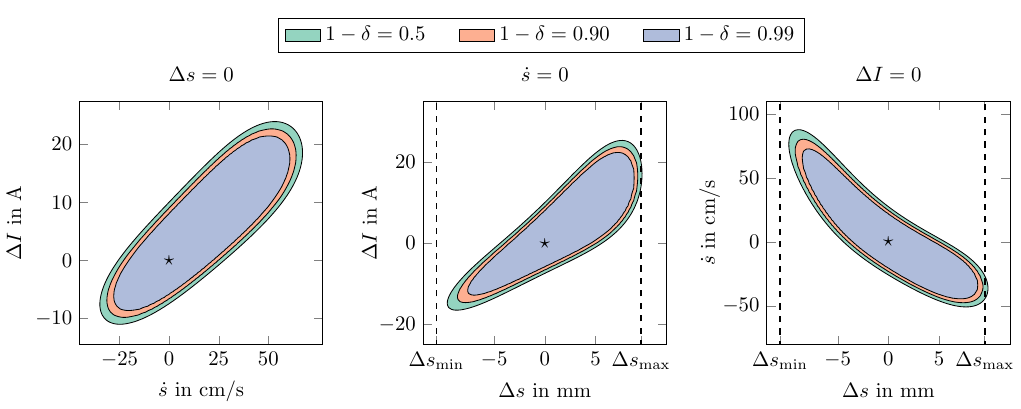}
    \caption{The estimated safe-ROA~$\mathcal{R}_\delta$ for different confidence levels shown as contour lines in the state space.}
    \label{fig:safeROA_slices}
\end{figure*}  
In the following, the proposed Algorithm~\ref{alg:certified-expansion} is applied to the Maglev system.
The simulation model includes an additional state constraint on the air gap, i.e., $\Delta s \in [\Delta s_{\min},\Delta s_{\max}]$, which defines the physical limits of the air gap, i.e. when the electromagnet hits the guideway or when sensor limits are reached.
Furthermore, it allows applying realistic guideway movements~$z_\mrm{gw}(t)$ as external disturbances during simulation.
The NMPC controller is implemented using the GRAMPC toolbox~\cite{EnglertEtAl19}, while the simulation is performed using the TR.Mechatron toolbox~\cite{DignathEtAl25}.
For the GP classifier, the squared exponential covariance function~\eqref{eq:kernel} with automatic relevance determination (ARD) is used to allow different length-scales per state dimension.
Furthermore, the inputs for GP learning are scaled for numerically stable learning of the hyperparameters~$\bm{\theta}$, which are obtained by maximizing the log-marginal likelihood using the training dataset at each iteration of the active learning loop.
To make the optimization~\eqref{eq:active_learning_optimization} numerically tractable, it is solved by random search with 4000 samples over the bounded state space domain~$\Omega$.
The state space domain is defined as $\Omega = [-15, 40] \times [-100, 100] \times [-30, 70]$, where the state variables are given in $\mathrm{mm}$, $\mathrm{cm/s}$, and $\mathrm{A}$, respectively.
For the labeling, $T_\mrm{sim}=5\,\mrm{s}$ and $\epsilon=0.1$ are chosen.

\subsection{Safe-ROA Approximation of the Maglev System}
Following Algorithm~\ref{alg:certified-expansion}, an initial dataset~$\mathcal{D}_0$ is constructed by sampling 256 initial states uniformly over the bounded state space~$\Omega$ and performing the closed-loop simulations without external disturbances.
Then, the active learning loop is run for an additional 300 iterations, resulting in a total of 556 closed-loop simulations to construct the safe-ROA estimate~$\mathcal{R}_\delta$ visualized in Fig.~\ref{fig:safeROA_slices}.
Three slices of the 3D state space are shown, with contour lines representing different confidence levels.
Notably, the resulting safe-ROA is smaller than the region enclosed by the air gap constraint.
Thus, there exist states which don't violate the physical air gap limits, but from which the NMPC controller is not able to recover.
However, once $\mathcal{R}_{\delta}$ is computed, the safety backup can be activated as soon as the system leaves $\mathcal{R}_{\delta}$ to avoid dangerous situations.

\begin{figure}[t]
    \centering
    \includegraphics{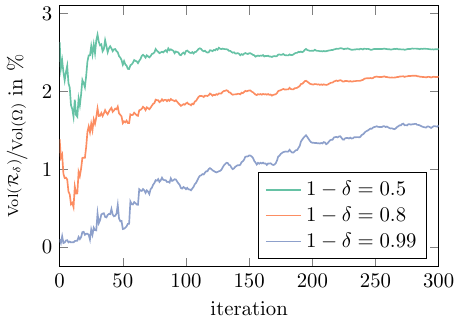}
    \caption{Volume of the estimated safe-ROA~$\mathcal{R}_\delta$ for different confidence levels over active learning iterations.}
    \label{fig:convergence}
\end{figure}

Fig.~\ref{fig:convergence} shows the volume of the estimated safe-ROA~$\mathcal{R}_\delta$ over the active learning iterations for different confidence levels.
It can be observed that the safe-ROA estimates converge after approximately 250 active learning iterations.
Evidently, the volume of the safe-ROA decreases for higher required confidence levels.
While a high confidence level is generally desirable for safety-critical applications, it also results in a smaller safe-ROA, which may lead to more frequent activation of the backup safety system.
However, this is a trade-off that has to be made in practise by the application engineer.

\subsection{Closed-loop Simulation of a Safety Critical Scenario}
To validate the approach in a realistic ride scenario, a closed-loop simulation with guideway disturbances is performed.
The uneven guideway profile is taken from real measurement data.
The disturbance is amplified such that the system is operating close to the safety limits.
The GP classifier is used to evaluate the current state at each control sampling step, deciding whether the NMPC controller may be applied or the fallback strategy has to be invoked.
To make the GPC classification more robust and to avoid activating the fallback controller even when the system only briefly leaves the safe-ROA, a debouncing filter is implemented.
This may happen in cases where the system is pushed back into the safe-ROA by a random guideway disturbance, which would lead to unnecessary activation of the backup strategy.
With this, the backup strategy is only activated if the state remains outside the safe-ROA for more than $10\,\mathrm{ms}$, which introduces a small delay in the detection but still allows for a timely reaction.
\begin{figure}[t]
    \centering
    \includegraphics{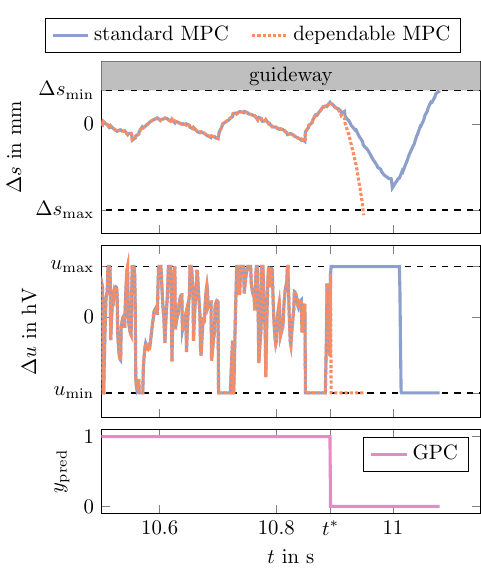}
    \caption{Air gap and control input comparison between standard MPC and the dependable MPC framework. The unsafe situation is detected at $t_*$ and an emergency shutdown is triggered, preventing guideway contact.}
    \label{fig:closed_loop_sim_crash}
\end{figure}

Fig.~\ref{fig:closed_loop_sim_crash} shows the air gap signal $\Delta s$ and the applied control input~$\Delta u$,
comparing the regular NMPC controller with the dependable NMPC design.
While in the beginning, the NMPC controller is able to keep the air gap error close to zero despite the external disturbances, it eventually fails to keep the system stable and crashes into the guideway at around $t=11.1\,\mathrm{s}$.
In contrast, the GP classifier is able to detect the critical situation already at $t^*=10.9\,\mathrm{s}$, which is when the system's state leaves the safe-ROA~$\mathcal{R}_{0.5}$.
Note that this is detected approximately $200\,\mathrm{ms}$ before the crash, as the GP classifier is based on closed-loop trajectories over a long time horizon.
Compared to the NMPC prediction horizon of $T=50\,\mathrm{ms}$, this lead time is sufficient to safely react to the critical situation.
At this point, the fallback safety strategy is activated, which in this case simply involves shutting off the half-magnet completely by setting $u=u_\mathrm{min}$ until the magnet's current reaches~$0\,\mathrm{A}$.
In the real vehicle, the neighboring magnets then take over the load, see~\cite{KarglEtAl25,SchmidEtAl21} for details on this kind of scenario.
Even though this is a simple fallback strategy, it is here sufficient to avoid contact between magnet and guideway, thereby preventing damage to the system.

\section{Conclusion}
The presented method allows to efficiently approximate safe operating regions for Maglev control using GPC and active learning.
This enables a significant reduction in the number of required closed-loop simulations for controller iteration and validation.
While the proposed dependable control architecture is demonstrated on a Maglev system, it can be applied to any safety-critical control system with a black-box closed-loop model.
For real-time implementation, sparse Gaussian processes or a combination with the approach presented in~\cite{SchmidEbelEberhard22} can be considered.
Future research will also explore how more sophisticated fallback strategies can be implemented, depending on the specific scenario and available resources.


\end{document}